\documentclass[journal,onecolumn]{IEEEtran}
\usepackage{amsmath,amssymb,mathtools}
\usepackage{booktabs}
\usepackage{array}
\usepackage{multirow}
\usepackage{cite}
\usepackage{url}

\newtheorem{theorem}{Theorem}
\newtheorem{proposition}{Proposition}

\newtheorem{corollary}{Corollary}
\newtheorem{remark}{Remark}

\newcommand{\Z}{\mathbb{Z}}

\begin{document}

% Paper title
\title{Common-Refinement Theory for Quotient Compressions of Binary Ideal Sequences}

% Author names and affiliations
\author{Xiaojun~Zhang and~Ziyi~Huang%
\thanks{X. Zhang and Z. Huang are with the School of Mathematical Sciences, University of Electronic Science and Technology of China (e-mail: sczhxj@uestc.edu.cn).}%
\thanks{This work was supported in part by the National Natural Science Foundation of China under Grant 62371094.}%
\thanks{Corresponding author: Xiaojun Zhang.}}

\maketitle

\begin{abstract}
The existence problem for binary ideal sequences asks which periods admit ideal periodic autocorrelation, or equivalently, which cyclic Hadamard difference sets exist. Classical quotient-compression and multiplier methods provide strong necessary conditions, but quotient data at different divisors are usually analyzed separately even though they must arise from the same underlying difference set. We introduce an affine-equivariant common-refinement theory that makes this global compatibility explicit. Multiplier-invariant quotient compressions are organized into a refinement hierarchy whose projection maps are represented by nonnegative integer matrices, converting simultaneous realizability into a bounded integer-image problem and, at the full-group level, into a binary-image problem. This structure yields an exact generating-function characterization together with modular-gap, lattice, and simultaneous-refinement obstructions that go beyond independent quotient tests. Under a deliberately restricted uniform protocol below 10,000, terminal-refinement tests alone exclude 300 additional candidate periods beyond the corresponding local baseline, without using nonzero contracted correlation equations or case-specific common refinements. As representative applications illustrating three different forms of the theory, we select three of the seven long-standing open cases below 10,000 listed by Baumert and Gordon and prove nonexistence for periods 9215, 8835, and 9135 through full-group refinement, multilevel common refinement, and direct common refinement, respectively, completed by short exact computational verification. For period 9215, a quotient compression satisfying the complete contracted correlation equations, multiplier invariance, and the relevant lower-quotient projections still admits no full-group binary refinement, explicitly demonstrating the additional information captured by common-refinement realizability.
\end{abstract}


% Required by IEEEtran for peer-review mode; ignored in non-peerreview mode.
\IEEEpeerreviewmaketitle

\section{Introduction}
\IEEEPARstart{B}{inary} periodic sequences with small out-of-phase autocorrelation are fundamental in spread-spectrum communication, synchronization, ranging, radar and sonar waveform design, and cryptographic sequence generation \cite{GolombGong,HellesethKumar,SarwatePursley}. More broadly, difference sets and almost difference sets provide a standard combinatorial framework for studying optimal and near-optimal periodic correlation \cite{ArasuEtAl,Schmidt2016,JungnickelPott,JungnickelSurvey,Stinson}.

Let
\begin{equation}
 a=(a_0,a_1,\ldots,a_{N-1}),\qquad a_i\in\{+1,-1\},
\end{equation}
be a binary sequence of odd period $N$.  Its periodic autocorrelation is
\begin{equation}
 R_a(\tau)=\sum_{i=0}^{N-1}a_i a_{i+\tau},\qquad \tau\in\Z_N,
 \label{eq:pacf}
\end{equation}
where subscripts are reduced modulo $N$.  The sequence is \emph{ideal} if
\begin{equation}
 R_a(\tau)=-1,\qquad \tau\neq0.
 \label{eq:ideal}
\end{equation}
The equivalence between such sequences and cyclic Hadamard difference sets is classical; see, for example, \cite{Baumert,GolombGong,SongGolomb1994}.  After a global sign change, one may assume $\sum_i a_i=1$ and define
\begin{equation}
 D=\{i\in\Z_N:a_i=-1\}.
\end{equation}
Then $a$ is ideal if and only if $D$ is a cyclic difference set with parameters
\begin{equation}
 \left(N,\frac{N-1}{2},\frac{N-3}{4}\right),
 \label{eq:hadparams}
\end{equation}
so necessarily $N\equiv3\pmod4$.

Several infinite construction families are known, but they occur in only a few arithmetic classes of periods. Prime periods $p\equiv3\pmod4$ arise from Paley's quadratic-residue construction \cite{Paley}, while Hall's sextic-residue construction gives further inequivalent examples for certain primes \cite{Hall1956}. Products of twin primes arise from the classical twin-prime/Jacobi construction \cite{StantonSprott,Turyn}. Periods $2^m-1$ arise from Singer difference sets and maximal-length shift-register sequences \cite{Singer,GolombShift}; Gordon--Mills--Welch sequences and later trace or polynomial constructions provide additional examples at many such periods \cite{GMW,ScholtzWelch,Games,NoChungYun,NoGolombGong}. Generalized cyclotomic constructions provide further families of low-correlation sequences \cite{Ding1998,TangDing}.

This sparsity motivated the conjecture of Song and Golomb that the group order (equivalently, the sequence period) of a cyclic Hadamard difference set must be a prime, a product of twin primes, or one less than a power of two \cite{SongGolomb1994,GolombSong1997}. Classical parameter tests, character-theoretic restrictions, multipliers, and contracted difference-set equations eliminate many admissible parameter sets \cite{Baumert,HallRyser,Mann,Lander}. Song and Golomb verified the conjectured classification for all $N<10000$ except a finite list of cases \cite{SongGolomb1994}, and Kim and Song subsequently eliminated the four smallest cases in that list \cite{KimSong}. Baumert and Gordon later recorded the following seven parameters as \emph{Open} in their table of cyclic Hadamard difference sets below $10000$ \cite{BaumertGordon}:
\[
3439,\quad4355,\quad8591,\quad8835,\quad9135,\quad9215,\quad9423.
\]
Existing nonexistence methods based on quotient compression typically work at one quotient, or at several quotients treated separately. For a divisor $w\mid N$, the intersection numbers of a hypothetical difference set are compressed modulo $w$; the resulting vector is constrained by the contracted sum, square-sum, and correlation equations, while contracted multipliers impose additional orbit equalities \cite{Baumert,SongGolomb1994,KimSong,BaumertGordon}. When several divisors are used, these local systems are commonly analyzed one quotient at a time.

This quotientwise treatment does not use all of the structure inherited from the original difference set. Compressions at different divisors are not independent objects: they are projections of the same subset of $\Z_N$. Hence locally admissible quotient solutions must also satisfy compatibility relations and, ultimately, admit a common refinement. A collection of quotient vectors may therefore satisfy every local contracted condition under consideration while still failing to arise from any global cyclic difference set. In difficult nonexistence problems, the obstruction can lie precisely in this incompatibility among quotient descriptions.

This observation motivates the present paper. Its contribution can be summarized at three levels.

Conceptually, we shift attention from the feasibility of individual quotient compressions to compatibility among them. In addition to asking whether a candidate compression is locally feasible at a given divisor, we ask whether locally feasible compressions at different divisors can arise simultaneously from the same difference set. The resulting obstruction need not be visible at any one quotient.

Theoretically, we express this common-origin requirement through affine multiplier orbits and refinement matrices. After quotient coordinates are grouped into affine multiplier orbits, projection between quotient levels is represented by a nonnegative integer matrix $M_{u,v}$. Requiring several quotient vectors to originate from a common finer compression becomes a bounded-image condition. These feasible images are nested as the common refinement is made finer; at the full cyclic group, the fine variables are binary and the condition becomes a binary-image constraint. The exact bounded image has a generating-function description that yields support and modular-gap obstructions, while stacked refinement maps enforce several quotient conditions simultaneously.

Methodologically, the resulting restrictions are strictly stronger than the specified quotientwise conditions. Proposition~\ref{prop:strict-separation} gives an explicit separation at $N=9215$: a modulus-$485$ compression satisfies all $484$ nonzero contracted correlation equations, multiplier-orbit invariance, and the compatible projections modulo $5$ and $97$, but fails the full-group binary-image condition. Thus the refinement test is not merely a reformulation of those local equations and projections. Section~III also evaluates a deliberately restricted, uniform fragment of the theory below $10000$, using only a few multiplier actions, quotients with very few affine orbits, the first two contracted moments, and elementary terminal-refinement tests. Under this restricted protocol, and without any nonzero contracted correlation equation or case-specific common-refinement construction, refinement eliminates $300$ additional candidate periods beyond the corresponding local baseline. The stronger refinements developed later then demonstrate the resolving power of the common-refinement theory by settling three of the seven long-standing open cases below $10000$ listed by Baumert and Gordon, namely $N=9215$, $8835$, and $9135$. The contradictions are obtained through full-group refinement, multilevel common refinement, and direct common refinement, respectively.

The common-refinement theory developed here builds on several classical ingredients, including the ideal-sequence/difference-set correspondence, the contracted difference-set equations, and the contracted multiplier theorem. Its new contribution is to organize quotient compressions at different levels into a single refinement structure and to impose the resulting global realizability requirement: locally admissible quotient data must arise from a common finer orbit vector and hence belong to its bounded image. This viewpoint leads naturally to a hierarchy of new compatibility obstructions, including exact-support, modular-gap, and simultaneous-refinement conditions, and thereby exposes structural information that cannot be detected by quotientwise analysis alone.
 
The remainder of the paper is organized as follows. Section~II reviews the classical background on cyclic Hadamard difference sets, quotient compression, and multiplier techniques. Section~III develops the affine-equivariant common-refinement theory and derives its principal consequences. Sections~IV--VI apply the theory to resolve three of the seven long-standing open cases below $10000$ listed by Baumert and Gordon, proving nonexistence for $N=9215$, $8835$, and $9135$ through full-group refinement, multilevel common refinement, and direct common refinement, respectively. Section~VII presents the exact computational verification that completes the finite residual eliminations in these three nonexistence proofs, and Section~VIII concludes the paper.

\section{Classical Background and Quotient Compression}
We first collect the standard quotient identities and multiplier results used throughout. We write $\Z_m=\Z/m\Z$ and reduce indices modulo the relevant group order. For a real polynomial $P(x)=\sum_i p_i x^i$ in $\mathbb{R}[x]/(x^m-1)$, define
\begin{equation}
 P^*(x)=\sum_i p_i x^{-i},\qquad J_m(x)=1+x+\cdots+x^{m-1}.
\end{equation}
The coefficient of $x^s$ in $PP^*$ is the periodic correlation $\sum_i p_{i+s}p_i$. The equivalent Fourier formulation is the standard finite Wiener--Khinchin identity; see, e.g., \cite{GolombGong}. We work on the coefficient side throughout.

\begin{proposition}[Ideal sequences and cyclic Hadamard difference sets \cite{Baumert,GolombGong,SongGolomb1994}]
Let $a_i\in\{\pm1\}$ and $A(x)=\sum_i a_i x^i$.  After a global sign change, $a$ is ideal if and only if $D=\{i:a_i=-1\}$ is a cyclic difference set with parameters \eqref{eq:hadparams}.  Equivalently,
\begin{equation}
 A(x)A^*(x)=(N+1)-J_N(x).
 \label{eq:ideal-group-ring}
\end{equation}
\end{proposition}

For a general cyclic $(N,k,\lambda)$ difference set $D$, write $n=k-\lambda$ for its order and identify $D$ with its indicator polynomial $D(x)=\sum_{d\in D}x^d$.  The standard group-ring identity is
\begin{equation}
 D(x)D^*(x)=n+\lambda J_N(x).
 \label{eq:ds-group-ring}
\end{equation}
The usual character criterion is obtained by evaluating \eqref{eq:ds-group-ring} at the $N$th roots of unity \cite{Baumert,Pott,BethJungnickelLenz}.

Let $w\mid N$ and put $h=N/w$.  Define the quotient compression
\begin{align}
 b_w(i)&=|\{d\in D:d\equiv i\pmod w\}|,\label{eq:compression-a}\\
 B_w(x)&=\sum_{i\in\Z_w}b_w(i)x^i.\label{eq:compression}
\end{align}
Thus $0\le b_w(i)\le h$.

\begin{proposition}[Contracted difference-set equations \cite{Baumert,SongGolomb1994,KimSong,BaumertGordon}]
For every divisor $w\mid N$,
\begin{equation}
 B_w(x)B_w^*(x)=n+h\lambda J_w(x).
 \label{eq:contracted-ring}
\end{equation}
Equivalently,
\begin{align}
 \sum_i b_w(i)&=k, \label{eq:c1}\\
 \sum_i b_w(i)^2&=n+h\lambda, \label{eq:c2}\\
 \sum_i b_w(i)b_w(i+s)&=h\lambda,\qquad s\neq0. \label{eq:c3}
\end{align}
At every nonprincipal $w$th root of unity,
\begin{equation}
 |B_w(\omega_w^r)|^2=n,\qquad 1\le r<w.
\end{equation}
\end{proposition}

These are the usual residue-count identities obtained by reducing the elements of a difference set modulo a factor. Classical work also provides further restrictions on difference-set intersection numbers \cite{ArasuDavisJungnickelPott}. Such local restrictions form the classical starting point for the refinement analysis in Section~III.

For cyclic Hadamard parameters, it is often convenient to use the bipolar compression
\begin{equation}
 c_w(i)=h-2b_w(i),\qquad C_w(x)=\sum_i c_w(i)x^i.
 \label{eq:bipolar}
\end{equation}
Then \eqref{eq:ideal-group-ring} contracts to
\begin{equation}
 C_w(x)C_w^*(x)=(N+1)-hJ_w(x),
 \label{eq:bipolar-ring}
\end{equation}
so
\begin{align}
 \sum_i c_w(i)&=1,\label{eq:b1}\\
 \sum_i c_w(i)^2&=N-h+1,\label{eq:b2}\\
 \sum_i c_w(i)c_w(i+s)&=-h,\qquad s\neq0,\label{eq:b3}
\end{align}
and every $c_w(i)$ has the same parity as $h$ and satisfies $|c_w(i)|\le h$.

\begin{theorem}[Contracted multiplier theorem \cite{Baumert,BaumertGordon}]
\label{thm:contracted-multiplier}
Let $D$ be a cyclic $(N,k,\lambda)$ difference set of order $n=\prod_{\ell}p_\ell^{\alpha_\ell}$.  Let $w\mid N$ and let $t$ be coprime to $w$.  If for each prime divisor $p_\ell$ of $n$ there exists $j_\ell\ge1$ with
\begin{equation}
 p_\ell^{j_\ell}\equiv t\pmod w,
\end{equation}
then $t$ is a contracted multiplier at modulus $w$: for some $s\in\Z_w$,
\begin{equation}
 B_w(x^t)=x^s B_w(x).
 \label{eq:contracted-multiplier}
\end{equation}
If the affine shift can be removed by translation, then $B_w(x^t)=B_w(x)$ and the values $b_w(i)$ are constant on the multiplicative $t$-orbits of $\Z_w$.
\end{theorem}

\section{Affine-Equivariant Refinement}
Fix an ambient divisor $L\mid N$ and suppose that $t$ is a contracted multiplier at modulus $L$. Thus $\gcd(t,L)=1$ and, for some $\sigma\in\Z_L$,
\begin{equation}
 B_L(x^t)=x^\sigma B_L(x)\qquad\text{in }\Z[x]/(x^L-1).
 \label{eq:affine-mult}
\end{equation}
Projecting \eqref{eq:affine-mult} to any divisor $w\mid L$ gives the same relation modulo $x^w-1$. Define
\begin{equation}
 \phi_w(i)=ti-\sigma\pmod w.
 \label{eq:affine-action}
\end{equation}
Then $b_w(i)=b_w(\phi_w(i))$. Write the $\phi_w$-orbits as
\begin{equation}
 \mathcal O_w=\{O^{(w)}_1,\ldots,O^{(w)}_{r_w}\}.
\end{equation}
A translation $D\mapsto D+a$ replaces $\sigma$ by $\sigma+(t-1)a$ at every quotient. Hence, at the ambient modulus, it suffices to consider representatives for $\sigma$ modulo $\gcd(t-1,L)$; when this gcd is $1$, one may normalize to $\sigma=0$. Let
\begin{equation}
 \boldsymbol\beta_w=(\beta^{(w)}_1,\ldots,\beta^{(w)}_{r_w})^{T}
 \label{eq:orbit-value-vector}
\end{equation}
be the common values of $b_w$ on these orbits.

\subsection{Affine orbit refinement}
For $u\mid v\mid L$, let $\pi_{u,v}:\Z_v\to\Z_u$ be reduction modulo $u$. The ordinary quotient coefficients satisfy
\begin{equation}
 b_u(r)=\sum_{\substack{q\in\Z_v\\q\equiv r\pmod u}} b_v(q).
 \label{eq:nested-coeff}
\end{equation}
The map $\pi_{u,v}$ is $\phi$-equivariant, so each affine multiplier orbit in $\Z_v$ maps onto one affine multiplier orbit in $\Z_u$. Define
\begin{equation}
 (M_{u,v})_{ij}=
 \begin{cases}
 \displaystyle\frac{|O_j^{(v)}|}{|O_i^{(u)}|},
 &\pi_{u,v}(O_j^{(v)})=O_i^{(u)},\\[2mm]
 0,&\text{otherwise.}
 \end{cases}
 \label{eq:refinement-matrix}
\end{equation}
Whenever the ratio is nonzero, it is the constant fiber size of the equivariant projection and is therefore an integer.

\begin{theorem}[Affine-equivariant refinement theorem]
\label{thm:equivariant-refinement}
Assume \eqref{eq:affine-mult}. Then, for every $u\mid v\mid L$,
\begin{equation}
 \boldsymbol\beta_u=M_{u,v}\boldsymbol\beta_v,
 \label{eq:matrix-projection}
\end{equation}
and for $u\mid v\mid w\mid L$,
\begin{equation}
 M_{u,w}=M_{u,v}M_{v,w}.
 \label{eq:matrix-composition}
\end{equation}
The same projection matrices relate the orbit-value vectors of the bipolar compressions $c_w(i)=N/w-2b_w(i)$.
\end{theorem}
\begin{IEEEproof}
Because $\pi_{u,v}\circ\phi_v=\phi_u\circ\pi_{u,v}$, if $O_j^{(v)}$ maps to $O_i^{(u)}$, equivariance makes the restriction onto $O_i^{(u)}$ surjective with fiber size $|O_j^{(v)}|/|O_i^{(u)}|$. Since $b_v$ is constant on $O_j^{(v)}$, summing \eqref{eq:nested-coeff} over the fine orbits gives \eqref{eq:matrix-projection}. Along a quotient chain, each fine orbit maps through a unique intermediate orbit and the fiber multiplicities multiply, which gives \eqref{eq:matrix-composition}. Finally, $M_{u,v}\mathbf1=(v/u)\mathbf1$, so the affine transformation from $b_w$ to $c_w$ is preserved by the same matrices.
\end{IEEEproof}

\subsection{Common-Refinement Realizability}
For a family $\mathcal W=\{w_1,\ldots,w_s\}$ and a common refinement $V$ with $w_i\mid V\mid L$, put
\begin{equation}
 \mathcal M_{\mathcal W,V}=
 \begin{pmatrix}
 M_{w_1,V}\\[-1mm]\vdots\\[-1mm]M_{w_s,V}
 \end{pmatrix},\qquad h_V=\frac NV,
 \label{eq:stacked-matrix}
\end{equation}
and define the finite feasible image
\begin{equation}
 \mathcal F_{\mathcal W}(V)=
 \left\{\mathcal M_{\mathcal W,V}\mathbf z:
 \mathbf z\in\Z^{r_V},\ 0\le\mathbf z\le h_V\mathbf1\right\}.
 \label{eq:feasible-image}
\end{equation}

\begin{theorem}[Common-Refinement Theorem]
\label{thm:common-refinement}
Every realizable stacked orbit vector
\begin{equation}
 \boldsymbol\beta_{\mathcal W}:=
 \begin{pmatrix}
 \boldsymbol\beta_{w_1}\\[-1mm]\vdots\\[-1mm]\boldsymbol\beta_{w_s}
 \end{pmatrix}
\end{equation}
satisfies
\begin{equation}
 \boldsymbol\beta_{\mathcal W}\in\mathcal F_{\mathcal W}(V).
 \label{eq:bounded-image-membership}
\end{equation}
If $V\mid V'\mid L$ are two common refinements of $\mathcal W$, then
\begin{equation}
 \mathcal F_{\mathcal W}(V')\subseteq \mathcal F_{\mathcal W}(V).
 \label{eq:feasible-monotonicity}
\end{equation}
If the terminal refinement $V=N$ is available (and hence $L=N$), then
\begin{equation}
 \mathcal F_{\mathcal W}(N)=
 \mathcal M_{\mathcal W,N}\{0,1\}^{r_N}.
 \label{eq:binary-feasible-image}
\end{equation}
\end{theorem}
\begin{IEEEproof}
By Theorem~\ref{thm:equivariant-refinement}, each quotient vector satisfies $\boldsymbol\beta_{w_i}=M_{w_i,V}\boldsymbol\beta_V$. Stacking these identities gives \eqref{eq:bounded-image-membership}, since the entries of $\boldsymbol\beta_V$ are integers between $0$ and $h_V$.

For $V\mid V'$, write $\mathbf y=M_{V,V'}\mathbf z$ with $0\le\mathbf z\le h_{V'}\mathbf1$. Since $M_{V,V'}\mathbf1=(V'/V)\mathbf1$,
\begin{equation}
 0\le\mathbf y\le h_{V'}\frac{V'}V\mathbf1=h_V\mathbf1.
\end{equation}
Equation \eqref{eq:matrix-composition} gives $\mathcal M_{\mathcal W,V'}\mathbf z=\mathcal M_{\mathcal W,V}\mathbf y$, proving \eqref{eq:feasible-monotonicity}. If $V=N$, then $b_N$ is the binary indicator of $D$ and is constant on every full-group orbit, which gives \eqref{eq:binary-feasible-image}.
\end{IEEEproof}

Theorem~\ref{thm:common-refinement} therefore gives a monotone hierarchy of necessary conditions: a finer common refinement can only remove candidates, and the terminal level imposes binary rather than merely bounded fine variables.

\subsection{Consequences and refinement hierarchy}
\begin{corollary}[Exact generating-function characterization]
\label{cor:lift-value}
Let $\mathbf m_j$ be the $j$th column of $\mathcal M_{\mathcal W,V}$. For $\boldsymbol\gamma=(\gamma_1,\ldots,\gamma_R)^T\in\Z^R$, write $\mathbf X^{\boldsymbol\gamma}=X_1^{\gamma_1}\cdots X_R^{\gamma_R}$. Then $\mathcal F_{\mathcal W}(V)$ is exactly the exponent support of
\begin{equation}
 \Psi_{\mathcal W,V}(\mathbf X)=
 \prod_{j=1}^{r_V}
 \left(1+\mathbf X^{\mathbf m_j}+\cdots+
 \mathbf X^{h_V\mathbf m_j}\right).
 \label{eq:multivariate-lift-polynomial}
\end{equation}
If $V=N$, then $h_V=1$ and the factors reduce to $1+\mathbf X^{\mathbf m_j}$. For one coarse orbit, if the nonzero row entries are $d_1,\ldots,d_q$, the admissible value set is
\begin{equation}
 \left\{\sum_{j=1}^q d_jz_j:0\le z_j\le h_V\right\},
 \label{eq:lift-value-set}
\end{equation}
with generating polynomial
\begin{equation}
 \prod_{j=1}^q(1+X^{d_j}+\cdots+X^{h_Vd_j}),
 \label{eq:lift-polynomial}
\end{equation}
and, when $V=N$, this becomes $\prod_j(1+X^{d_j})$.
\end{corollary}
This follows by expanding \eqref{eq:multivariate-lift-polynomial}: each monomial chooses one admissible fine-orbit value and records its stacked image as the exponent vector.

At the terminal level, the exact binary-image condition yields a particularly effective arithmetic obstruction. The following theorem extracts this obstruction in a form that can be applied directly from the orbit-refinement weights.
\begin{theorem}[Terminal Modular-Gap Theorem]
\label{thm:modgap}
Take the terminal refinement $V=N$. Fix one coarse orbit and let the nonzero entries in the corresponding row of $M_{w,N}$ be $d_1,\ldots,d_q$. For an integer $g\ge2$, write
\begin{equation}
 r_j=d_j-g\left\lfloor\frac{d_j}{g}\right\rfloor\in\{0,1,\ldots,g-1\},
 \qquad B_g=\sum_{j=1}^{q}r_j.
 \label{eq:modgap-B}
\end{equation}
If $B_g\le g-2$, then every realizable coarse orbit value $\beta$ satisfies
\begin{equation}
 \beta\bmod g\in
 \left\{\sum_{j=1}^{q}r_j\varepsilon_j:\varepsilon_j\in\{0,1\}\right\}
 \subseteq\{0,1,\ldots,B_g\}.
 \label{eq:modgap-residue}
\end{equation}
Consequently, any locally admissible value whose least nonnegative residue modulo $g$ exceeds $B_g$ is globally impossible.
\end{theorem}
\begin{IEEEproof}
At $V=N$, Theorem~\ref{thm:common-refinement} gives
$\beta=\sum_j d_j\varepsilon_j$ with $\varepsilon_j\in\{0,1\}$. Reducing modulo $g$ gives
$\beta\equiv\sum_j r_j\varepsilon_j\pmod g$. Since
$0\le\sum_j r_j\varepsilon_j\le B_g\le g-2<g$, no modular wraparound is possible, and the least nonnegative residue of $\beta$ is exactly one of the subset sums displayed in \eqref{eq:modgap-residue}.
\end{IEEEproof}

The criterion depends only on orbit arithmetic: the weights $d_j=|O_j^{(N)}|/|O_i^{(w)}|$ depend on $(N,w,t,\sigma)$ and not on the unknown difference set. Thus $B_g$ is known before any residual correlation search. If the contracted equations or another local argument force a coarse value into a forbidden residue class, nonexistence follows immediately. A useful special case occurs when the nonzero row weights consist of $\alpha$ copies of $g$ and $\beta$ copies of $1$; then $B_g=\beta$, so every residue larger than $\beta$ is forbidden whenever $\beta\le g-2$.

The exact support also admits a standard lattice relaxation.
\begin{corollary}[Smith-normal-form lattice obstruction]
\label{cor:snf}
Let $\mathcal M=\mathcal M_{\mathcal W,V}$ have rank $\rho$, and let
\begin{equation}
 U\mathcal M Q=\operatorname{diag}(d_1,\ldots,d_\rho,0,\ldots,0),
 \qquad d_i\mid d_{i+1},
 \label{eq:snf}
\end{equation}
be a Smith normal form, where $U$ and $Q$ are unimodular. If $\mathbf y\in\mathcal F_{\mathcal W}(V)$, then
\begin{align}
 d_i&\mid (U\mathbf y)_i, &&1\le i\le\rho,\label{eq:snf-div}\\
 (U\mathbf y)_i&=0, &&i>\rho.\label{eq:snf-zero}
\end{align}
Thus these conditions give a necessary lattice obstruction to common-refinement realizability. In general, they are weaker than the exact bounded-image condition of Corollary~\ref{cor:lift-value}.
\end{corollary}
\begin{IEEEproof}
If $\mathbf y\in\mathcal F_{\mathcal W}(V)$, then $\mathbf y=\mathcal M\mathbf z$ for some integral vector $\mathbf z$ satisfying the prescribed bounds. Since $Q$ is unimodular, $\mathbf z'=Q^{-1}\mathbf z$ is integral. Hence
\begin{equation}
 U\mathbf y
 =U\mathcal M\mathbf z
 =(U\mathcal M Q)\mathbf z'
 =\operatorname{diag}(d_1,\ldots,d_\rho,0,\ldots,0)\mathbf z'.
\end{equation}
Therefore $d_i\mid(U\mathbf y)_i$ for $1\le i\le\rho$, while $(U\mathbf y)_i=0$ for $i>\rho$. These conditions characterize membership in the integer column lattice of $\mathcal M$, but they do not impose the bounds on the preimage vector and are therefore, in general, weaker than exact bounded-image membership.
\end{IEEEproof}

The strictness of common refinement is already visible at the level of the refinement maps themselves, independently of any difference-set parameters. The following small example isolates this compatibility phenomenon in its simplest form.
\begin{proposition}[Strictness of Common Refinement]
\label{prop:stacking-strict}
Individual binary realizability at two quotient levels, even when the two quotient descriptions have the same cardinality, does not in general imply their simultaneous realizability through a common binary refinement.
\end{proposition}
\begin{IEEEproof}
Take $t=5\equiv-1\pmod6$ and the quotients $2$ and $3$ of $6$. The full-group $t$-orbits are $\{0\}$, $\{1,5\}$, $\{2,4\}$, and $\{3\}$, and the corresponding refinement matrices are
\begin{equation}
 M_{2,6}=\begin{pmatrix}1&0&2&0\\0&2&0&1\end{pmatrix},\qquad
 M_{3,6}=\begin{pmatrix}1&0&0&1\\0&1&1&0\end{pmatrix}.
 \label{eq:z6-matrices}
\end{equation}
Consider $\boldsymbol\beta_2=(1,1)^T$ and $\boldsymbol\beta_3=(0,1)^T$. Each vector is individually binary realizable: $\boldsymbol\beta_2$ is realized by $(1,0,0,1)^T$, whereas $\boldsymbol\beta_3$ is realized by $(0,1,0,0)^T$. In both cases the corresponding binary orbit selection contains two elements of $\Z_6$, so the two quotient descriptions also have the same cardinality.

Suppose now that a common binary refinement $\mathbf x$ existed. The equation $M_{2,6}\mathbf x=(1,1)^T$ forces $\mathbf x=(1,0,0,1)^T$. But then $M_{3,6}\mathbf x=(2,0)^T\ne(0,1)^T$. Thus the two quotient vectors are individually binary realizable but admit no common binary refinement.
\end{IEEEproof}

Proposition~\ref{prop:stacking-strict} shows that common refinement imposes genuinely new compatibility information: separate binary realizability of the quotient descriptions does not guarantee that they arise from the same underlying binary object.

The preceding results yield a hierarchy of necessary conditions. Individual quotient feasibility is weaker than stacked feasibility; by \eqref{eq:feasible-monotonicity}, a coarser common refinement is weaker than a finer one; the Smith-normal-form lattice test is weaker than exact bounded support; and the terminal full-group test imposes binary rather than merely bounded fine variables.

\subsection{Exclusion Power Under Restricted Uniform Tests}
The preceding results describe the refinement framework itself. We next examine whether the additional compatibility information has practical effect beyond the formal statements. The goal is not to measure the full resolving power of the method, which would require period-dependent choices of quotient levels, complete contracted correlation systems, and possibly multilevel common refinements. Instead, we deliberately restrict attention to weak, uniform tests. Effectiveness under these restrictions indicates that the obstruction is not confined to the three principal parameter sets.

Table~\ref{tab:modgap-examples} first records three representative manifestations of the Terminal Modular-Gap Theorem. The cases $N=27$ and $N=627$ give compact historical recoveries, while the $N=9215$ entry anticipates the full-group obstruction used later in Section~IV.

\begin{table}[t]
\caption{Representative instances of the Terminal Modular-Gap Theorem. Here $d^{[m]}$ denotes $m$ copies of $d$.}
\label{tab:modgap-examples}
\centering
\begin{tabular}{c c c c c l}
\toprule
$N$ & $w$ & terminal row weights & $g$ & $B_g$ & consequence\\
\midrule
$27$ & $3$ & $9$ & $9$ & $0$ & $\beta\equiv0\pmod9$\\
$627$ & $19$ & $5^{[6]},1^{[3]}$ & $5$ & $3$ & $\beta\not\equiv4\pmod5$\\
$9215$ & $485$ & $3^{[6]},1$ & $3$ & $1$ & $\beta\equiv0,1\pmod3$\\
\bottomrule
\end{tabular}
\end{table}

\subsubsection{Two illustrative recoveries: periods $27$ and $627$}
The next two examples do not give new nonexistence results: both periods were already ruled out by Song and Golomb \cite{SongGolomb1994}. Their purpose is to illustrate how the refinement image recasts classical cyclotomic-coset reasoning as a direct support test.

\begin{proposition}[Refinement obstruction at $N=27$]
\label{prop:n27}
The affine-equivariant binary-image condition directly excludes a cyclic $(27,13,6)$ difference set.
\end{proposition}
\begin{IEEEproof}
Here $n=7$, so $t=7$ is a numerical multiplier. Since $\gcd(7-1,27)=3$, translate so that $\sigma\in\{0,1,2\}$. At $w=3$, if $\sigma=1$ or $2$, then $\phi_3(i)=i-\sigma$ is a $3$-cycle; hence the three quotient values are equal, contradicting their sum $13$.

For $\sigma=0$, the contracted equations give
\begin{equation}
 b_0+b_1+b_2=13,\qquad b_0^2+b_1^2+b_2^2=61,
 \label{eq:n27-local}
\end{equation}
whose bounded integral solutions are the six permutations of $(3,4,6)$, as in the classical $3$-cosets test \cite{SongGolomb1994}. Under $i\mapsto7i$ on $\Z_{27}$, each of the residue classes $1$ and $2$ modulo $3$ is the image of one full-group orbit of length $9$. Thus the corresponding terminal rows have the single weight $9$. Theorem~\ref{thm:modgap} with $g=9$ gives $b_1\equiv b_2\equiv0\pmod9$, contradicting every permutation of $(3,4,6)$.
\end{IEEEproof}

\begin{proposition}[Modular-gap obstruction at $N=627$]
\label{prop:n627}
The terminal refinement at quotient $19$ directly excludes a cyclic $(627,313,156)$ difference set.
\end{proposition}
\begin{IEEEproof}
Here $n=157$, so take $t=157$. Since $\gcd(156,627)=3$, it suffices to consider $\sigma\in\{0,1,2\}$. Modulo $19$, $t\equiv5$.

If $\sigma=0$, the affine orbit lengths on $\Z_{19}$ are $(1,9,9)$, and the first two contracted equations force
\begin{equation}
 (25,14,18)\quad\text{or}\quad(25,18,14).
 \label{eq:n627-local0}
\end{equation}
For either length-$9$ coarse orbit, the corresponding row of $M_{19,627}$ has six entries $5$ and three entries $1$. Theorem~\ref{thm:modgap} with $g=5$ has $B_5=3$, so the residue $4\pmod5$ is forbidden. Since $14\equiv4\pmod5$, both local vectors are impossible.

If $\sigma=1$ or $2$, the quotient orbit lengths are $(9,9,1)$ and the moment equations force $(14,18,25)$ or $(18,14,25)$. The singleton coarse orbit has terminal row weights $(15,15,3)$. With $g=3$, Theorem~\ref{thm:modgap} gives $B_3=0$, so its value must be divisible by $3$; the required value $25$ is not. Thus all affine multiplier classes are excluded.
\end{IEEEproof}

\subsubsection{A restricted uniform scan below $10000$}
To examine the same phenomenon on a broader range, we use the classical range considered in \cite{SongGolomb1994,BaumertGordon}. The test set consists of the $1867$ candidate periods $N<10000$ outside the prime, twin-prime-product, and $2^m-1$ construction families.

The scan deliberately uses only a small fraction of the information available in Theorems~\ref{thm:equivariant-refinement} and~\ref{thm:common-refinement}. Specifically, it uses (i) at most three numerical multipliers supplied by the contracted multiplier theorem, with prime divisors of the difference-set order tested first; (ii) affine shift classes with $\gcd(t-1,N)\le9$; (iii) proper quotients having at most three affine multiplier orbits; (iv) only the first two bipolar moment equations \eqref{eq:b1}--\eqref{eq:b2}; and (v) elementary terminal-refinement tests, first via Theorem~\ref{thm:modgap} with $2\le g\le16$ and then via the exact terminal support in Corollary~\ref{cor:lift-value}. No nonzero contracted correlation equation \eqref{eq:b3}, case-specific simultaneous common refinement, or multilevel refinement chain is used. The exact implementation, including the ordering and tie-breaking choices required to make the scan reproducible, is supplied with the computational verification.

Under the corresponding restricted local baseline---affine multiplier symmetry together with only the first two moments---$838$ periods remain feasible. The modular-gap condition eliminates $227$ of these survivors, and exact terminal binary-image support eliminates a further $73$. Thus terminal refinement excludes $300$ additional periods that survive the same restricted local analysis, before any nonzero contracted correlation equation or tailored common-refinement construction is used. Table~\ref{tab:benchmark} summarizes the incremental effect.

\begin{table}[t]
\caption{Effect of terminal refinement under a deliberately restricted uniform protocol}
\label{tab:benchmark}
\centering
\begin{tabular}{l r r}
\toprule
Condition added & Additional exclusions & Survivors \\
\midrule
Restricted local baseline & -- & 838 \\
Terminal modular-gap test & 227 & 611 \\
Exact terminal support & 73 & 538 \\
\bottomrule
\end{tabular}
\end{table}

The $538$ survivors in Table~\ref{tab:benchmark} reflect only the deliberately restricted protocol and do not delimit the reach of the common-refinement theory. The full framework allows complete contracted correlation systems, stronger or period-specific multipliers, exact simultaneous refinement, and multilevel common refinements. Although this weak scan eliminates none of the seven cases listed as open in Section~I, the stronger refinements developed in Sections~IV--VI resolve three of them, namely $N=9215$, $8835$, and $9135$. Thus the scan already demonstrates substantial exclusion power under severe restrictions, while the full theory is strong enough to settle genuinely difficult open cases.

\subsection{Strict separation from quotientwise conditions}
The preceding examples and scan address breadth under deliberately weak use of the framework. We next ask a different question: whether refinement contributes information beyond a complete set of local quotient equations in a concrete difficult case.
\begin{proposition}[A locally feasible compression that does not lift]
\label{prop:strict-separation}
At $N=9215$, the full-group binary-image condition \eqref{eq:binary-feasible-image} is not implied by the complete contracted equations at quotient size $485$, multiplier-orbit invariance, and the compatible projections to quotient sizes $5$ and $97$.
\end{proposition}
\begin{IEEEproof}
Here $\gcd(2-1,9215)=1$, so normalize the affine multiplier to $\sigma=0$. On $\Z_{485}$ there is one orbit of length $1$, one of length $4$, and ten of length $48$, represented by
\begin{equation}
 (r_1,\ldots,r_{10})=(1,5,7,11,13,17,25,29,47,53).
 \label{eq:9215-reps}
\end{equation}
Assign value $19$ to each short orbit and assign the long-orbit values
\begin{equation}
 (y_1,\ldots,y_{10})=(7,9,11,11,9,7,9,11,13,7).
 \label{eq:strict-witness}
\end{equation}
Expanding these orbit values to all $485$ coefficients gives
\begin{align}
 \sum_i b_{485}(i)&=4607,\\
 \sum_i b_{485}(i)^2&=46061,\\
 \sum_i b_{485}(i)b_{485}(i+s)&=43757,
 \qquad 1\le s\le484.
 \label{eq:strict-all-corr}
\end{align}
Thus all classical contracted equations hold. The same vector projects to $(883,931,931,931,931)$ modulo $5$, and to value $95$ at $0$ and $47$ at every nonzero residue modulo $97$.

For each length-$48$ orbit in $\Z_{485}$, its inverse image in $\Z_{9215}$ consists of one orbit of length $48$ and six orbits of length $144$. Hence the corresponding row of $M_{485,9215}$ has nonzero entries $1,3,3,3,3,3,3$, and the terminal lift polynomial is
\begin{equation}
 (1+X)(1+X^3)^6,
 \label{eq:9215-lift-poly}
\end{equation}
whose exponent support is
\begin{equation}
 \{0,1,3,4,6,7,9,10,12,13,15,16,18,19\}.
 \label{eq:9215-lift-support}
\end{equation}
The third value in \eqref{eq:strict-witness} is $11$, which is not in this support. Thus the compression satisfies the stated classical local conditions but lies outside $M_{485,9215}\{0,1\}^{r_{9215}}$.
\end{IEEEproof}

Proposition~\ref{prop:strict-separation} shows that common refinement provides information genuinely beyond the specified local quotient conditions. Together with the restricted scan above, it demonstrates both the broad exclusion power of the framework and its ability to detect incompatibilities invisible to complete local contracted equations. Sections~IV--VI then exploit stronger forms of the same principle to resolve three of the seven cases listed as open in Section~I.

\section{Nonexistence at $N=9215$}
\begin{theorem}
There is no cyclic $(9215,4607,2303)$ difference set.  Consequently, no binary ideal sequence of period $9215$ exists.
\end{theorem}
\begin{IEEEproof}
We proceed through four exact reductions.

\emph{1) Multiplier and primary quotient.}  The order is
\begin{equation}
 n=4607-2303=2304=2^8 3^2.
\end{equation}
Since $3^{43}\equiv2\pmod{9215}$ and $2$ is itself a power of the other prime divisor, the classical multiplier theorem makes $2$ a numerical multiplier.  Because $\gcd(2-1,9215)=1$, translate $D$ so that $2D=D$.

Take $w=485=5\cdot97$ and $h=19$.  Multiplication by $2$ on $\Z_{485}$ has one orbit of length $1$, one of length $4$, and ten of length $48$.  We use the long-orbit representatives in \eqref{eq:9215-reps}. Let $a$ and $b$ be the intersection numbers on the short orbits and let $y_j$ be the values on the ten long orbits.  The first two contracted equations are
\begin{align}
 a+4b+48\sum_{j=1}^{10}y_j&=4607,\label{eq:9215m1}\\
 a^2+4b^2+48\sum_{j=1}^{10}y_j^2&=46061.\label{eq:9215m2}
\end{align}
Reducing modulo $48$ leaves only $(a,b)=(19,7)$ or $(19,19)$.  The first pair would imply
\begin{equation}
 \sum_j y_j=95,\qquad \sum_j y_j^2=948.
\end{equation}
With $\xi_j=2y_j-19$, all ten $\xi_j$ are odd but $\sum_j\xi_j^2=182\equiv6\pmod8$, whereas ten odd squares sum to $2\pmod8$.  Thus
\begin{equation}
 a=b=19,
 \qquad
 \sum_j y_j=94,
 \qquad
 \sum_j y_j^2=922.
 \label{eq:9215-primary}
\end{equation}

\emph{2) Compatible projections and orbit lifting.}  We next apply the terminal refinement condition in Theorem~\ref{thm:common-refinement}, together with the support consequence in Theorem~\ref{thm:modgap}. At quotient size $5$, the unique bounded integral orbit solution is $(883,931)$ on the orbits of lengths $1$ and $4$.  At quotient size $97$, the unique solution is $(95,47,47)$ on the orbits of lengths $1,48,48$.  Projecting the orbit representatives in \eqref{eq:9215-reps} gives
\begin{align}
 y_2+y_7&=18,\label{eq:9215p1}\\
 y_1+y_4+y_7+y_9+y_{10}&=47,\label{eq:9215p2}\\
 y_2+y_3+y_5+y_6+y_8&=47.\label{eq:9215p3}
\end{align}
To lift from $w=485$ to the full group, note that the inverse image of each length-$48$ orbit contains $912=48\cdot19$ points and decomposes as
\begin{equation}
 912=48+6\cdot144.
\end{equation}
The corresponding terminal row weights are $3^{[6]}$ and $1$. Theorem~\ref{thm:modgap} with $g=3$ gives $B_3=1$, and hence
\begin{equation}
 y_j\equiv0\ \text{or}\ 1\pmod3.
 \label{eq:9215mod3}
\end{equation}
Equivalently, the exact binary support is the exponent support of $(1+X)(1+X^3)^6$.

\emph{3) Centered finite classification.}  Put $z_j=y_j-9$.  Equations \eqref{eq:9215-primary}--\eqref{eq:9215mod3} become
\begin{align}
 \sum_{j=1}^{10}z_j&=4,&
 \sum_{j=1}^{10}z_j^2&=40,\label{eq:9215z1}\\
 z_2+z_7&=0,\label{eq:9215z2}\\
 z_1+z_4+z_7+z_9+z_{10}&=2,\label{eq:9215z3}\\
 z_2+z_3+z_5+z_6+z_8&=2,\label{eq:9215z4}
\end{align}
and
\begin{equation}
 z_j\in\{-6,-5,-3,-2,0,1,3,4,6\}.
\end{equation}
The two moments allow exactly ten unordered multisets.  After \eqref{eq:9215z2}--\eqref{eq:9215z4}, only four multiset types admit labeled realizations:
\begin{align}
 T_1&=\{-3,-2,0^{[4]},1^{[2]},3,4\},\\
 T_2&=\{(-3)^{[2]},0^{[2]},1^{[4]},3^{[2]}\},\\
 T_3&=\{(-2)^{[3]},0^{[3]},1,3^{[3]}\},\\
 T_4&=\{(-2)^{[2]},0^{[6]},4^{[2]}\}.
\end{align}
Their exact labeled counts are $2016$, $432$, $288$, and $144$, for a total of $2880$.

\emph{4) Two-shift verification.}  Each labeled tuple determines all $485$ coefficients: the two short orbits have value $19$ and the long orbit represented by $r_j$ has value $z_j+9$.  A realizable compression must satisfy
\begin{equation}
 R(s)=\sum_{i\in\Z_{485}}b_{485}(i)b_{485}(i+s)=43757,
 \qquad s\neq0.
\end{equation}
The exhaustive counts are shown in Table~\ref{tab:9215}. No candidate satisfies both shifts $1$ and $5$. This contradicts the contracted correlation equation \eqref{eq:c3}, so neither the difference set nor the corresponding ideal sequence exists.
\end{IEEEproof}

\begin{table}[t]
\caption{Exact residual verification for $N=9215$}
\label{tab:9215}
\centering
\begin{tabular}{lrrrr}
\toprule
Type & Candidates & $R(1)$ & $R(5)$ & Both\\
\midrule
$T_1$ & 2016 & 26 & 32 & 0\\
$T_2$ & 432  & 2  & 16 & 0\\
$T_3$ & 288  & 4  & 16 & 0\\
$T_4$ & 144  & 16 & 0  & 0\\
\midrule
Total & 2880 & 48 & 64 & 0\\
\bottomrule
\end{tabular}
\end{table}

\section{Nonexistence at $N=8835$}
\begin{theorem}
There is no cyclic $(8835,4417,2208)$ difference set.  Consequently, no binary ideal sequence of period $8835$ exists.
\end{theorem}
\begin{IEEEproof}
The proof constrains two quotient branches independently and then tests whether the surviving descriptions admit a common refinement. Here
\begin{equation}
 n=4417-2208=2209=47^2.
\end{equation}
The classical multiplier theorem makes $47$ a numerical multiplier.  Since $\gcd(46,8835)=1$, translate so that $47D=D$.  We use bipolar compressions throughout.

\emph{1) Seed quotients.}  Modulo $3$, the multiplier is $2$ with orbit lengths $1,2$; modulo $5$ it has orbit lengths $1,4$.  The moment equations \eqref{eq:b1}--\eqref{eq:b2} give the unique orbit-value pairs
\begin{equation}
 (c_3(0),c_3(\ast))=(63,-31),
 \qquad
 (c_5(0),c_5(\ast))=(-75,19).
 \label{eq:8835seeds}
\end{equation}

\emph{2) The $19\to57$ branch.}  Since $47^7\equiv23\pmod{57}$, the contracted multiplier $23$ at modulus $57$ reduces to $2$ modulo $3$ and to $4$ modulo $19$.  Under the latter action, the orbit representatives $(0,1,2)$ in $\Z_{19}$ have sizes $(1,9,9)$.  The complete local solutions are
\begin{align}
 A^{\rm sym}&=(-89,5,5),\\
 A^+&=(-71,17,-9),\\
 A^-&=(-71,-9,17).
 \label{eq:8835A}
\end{align}
At $57=3\cdot19$, write $u_i$ for the value above the zero class modulo $3$, $v_i$ for the common value above the nonzero orbit, and $d_i=u_i-v_i$.  Since $A_i=u_i+2v_i$,
\begin{equation}
 u_i=\frac{A_i+2d_i}{3},\qquad
 v_i=\frac{A_i-d_i}{3}.
\end{equation}
Projection to the unique mod-$3$ seed and comparison of square sums give
\begin{equation}
 d_0+9d_1+9d_2=94,
 \qquad
 d_0^2+9d_1^2+9d_2^2=942.
 \label{eq:8835d19}
\end{equation}
Parity, bounds, and the contracted correlations at modulus $57$ eliminate $A^{\rm sym}$ and leave exactly
\begin{equation}
 d^+=(76,14,-12),\qquad d^-=(76,-12,14),
\end{equation}
corresponding to $A^+$ and $A^-$.

\emph{3) The $31\to155$ branch.}  Since $47^9\equiv2\pmod{155}$, the same contracted multiplier acts as $2$ modulo both $5$ and $31$.  The orbit representatives in $\Z_{31}$
\begin{equation}
 (0,1,3,5,7,11,15)
\end{equation}
have sizes $(1,5,5,5,5,5,5)$.  Exhaustive solution of all contracted correlations gives nine orbit vectors: one Type-I vector,
\begin{equation}
 (91,-3,-3,-3,-3,-3,-3),
\end{equation}
six Type-II vectors, and two Type-III vectors
\begin{align}
 B^+&=(-29,-15,17,-15,-15,17,17),\\
 B^-&=(-29,17,-15,17,17,-15,-15).
 \label{eq:8835B}
\end{align}
The six Type-II vectors are retained in the accompanying exact verification; only their aggregate contribution is needed below.
At $155=5\cdot31$, write $d_j=u_j-v_j$ between the zero and nonzero mod-$5$ fibers.  Projection to \eqref{eq:8835seeds} and square-sum comparison give
\begin{equation}
 d_0+5\sum_{j=1}^{6}d_j=-94,
 \qquad
 d_0^2+5\sum_{j=1}^{6}d_j^2=942.
 \label{eq:8835d31}
\end{equation}
Exact screening under parity, bounds, and correlations leaves only $B^+$ and $B^-$, with
\begin{align}
 \delta^+&=(26,-20,12,-20,-20,12,12),\\
 \delta^-&=(26,12,-20,12,12,-20,-20).
\end{align}
The aggregate counts are shown in Table~\ref{tab:155}; its screening columns are cumulative.

\begin{table}[t]
\caption{Cumulative exact screening at quotient size $155$}
\label{tab:155}
\centering
\begin{tabular}{lrrrr}
\toprule
Class & Initial & $+5$ & $+15$ & All shifts\\
\midrule
I   & 0    & 0 & 0 & 0\\
II  & 1524 & 6 & 0 & 0\\
III & 380  & 2 & 2 & 2\\
\bottomrule
\end{tabular}
\end{table}

\emph{4) Common refinement at $589=19\cdot31$.}  Neither surviving quotient branch is contradictory by itself. The additional requirement is that the two locally feasible descriptions arise from the same finer compression. Here $h=15$ and $47^{34}\equiv498\pmod{589}$; this multiplier reduces to $4$ modulo $19$ and to $2$ modulo $31$.  The orbit sizes $(1,9,9)$ and $(1,5,5,5,5,5,5)$ are pairwise coprime, so every CRT orbit is one cell of a $3\times7$ array $X=(x_{ij})$.  For
\begin{equation}
 A\in\{A^+,A^-\},\qquad B\in\{B^+,B^-\},
\end{equation}
the orbit margins and square sum are
\begin{align}
 A_i&=\sum_{j=0}^{6}s_jx_{ij},\label{eq:589row}\\
 B_j&=\sum_{i=0}^{2}r_ix_{ij},\label{eq:589col}\\
 \sum_{i=0}^{2}\sum_{j=0}^{6}r_is_jx_{ij}^2&=8821,\label{eq:589sq}
\end{align}
with $r=(1,9,9)$, $s=(1,5,5,5,5,5,5)$, and
\begin{equation}
 x_{ij}\in\{-15,-13,\ldots,13,15\}.
\end{equation}
For each of the four pairs $(A,B)$, an exact meet-in-the-middle enumeration of \eqref{eq:589row}--\eqref{eq:589sq} gives $3210$ arrays.  The bipolar correlation requirement is
\begin{equation}
 \sum_{t\in\Z_{589}}c_{589}(t)c_{589}(t+s)=-15,
 \qquad s\neq0.
\end{equation}
Table~\ref{tab:589} gives the cumulative exact counts after imposing shifts $19$, $57$, and $1$. The terminal set is empty, contradicting the existence of $D$.
\end{IEEEproof}

\begin{table}[t]
\caption{Cumulative common-refinement verification at $w=589$}
\label{tab:589}
\centering
\begin{tabular}{lrrrr}
\toprule
$(A,B)$ & Initial & $+19$ & $+57$ & $+1$\\
\midrule
$(+,+)$ & 3210 & 59 & 3 & 0\\
$(+,-)$ & 3210 & 59 & 3 & 0\\
$(-,+)$ & 3210 & 59 & 3 & 0\\
$(-,-)$ & 3210 & 59 & 3 & 0\\
\midrule
Total   &12840 &236 &12 &0\\
\bottomrule
\end{tabular}
\end{table}

\section{Nonexistence at $N=9135$}
\begin{theorem}
There is no cyclic $(9135,4567,2283)$ difference set.  Consequently, no binary ideal sequence of period $9135$ exists.
\end{theorem}
\begin{IEEEproof}
The proof first classifies the two low quotients completely and then couples their surviving descriptions through a direct common refinement at modulus $203$. The order is
\begin{equation}
 n=4567-2283=2284=2^2\cdot571.
\end{equation}
Since $2^4\equiv571^{20}\equiv16\pmod{9135}$, Theorem~\ref{thm:contracted-multiplier} (with $w=N$) makes $16$ a numerical multiplier.  At modulus $203=7\cdot29$ we have $\gcd(15,203)=1$, so a translation normalizes the contracted action there.  Its projections are multiplication by $2$ modulo $7$ and by $16$ modulo $29$.  We again use bipolar coefficients.

\emph{1) Complete low-quotient classifications.}  Modulo $7$, the orbit representatives $(0,1,3)$ have sizes $(1,3,3)$.  Solving all contracted equations gives exactly
\begin{equation}
 \mathcal B_7=\left\{
 \begin{array}{l}
 (-59,-15,35),\ (-59,35,-15),\\
 (7,-37,35),\ (7,35,-37),\\
 (49,-37,21),\ (49,21,-37)
 \end{array}\right\}.
 \label{eq:B7}
\end{equation}
Modulo $29$, the orbit representatives $(0,1,2,4,8)$ have sizes $(1,7,7,7,7)$.  The complete set is
\begin{equation}
 \mathcal A_{29}=\left\{
 \begin{array}{l}
 (1,-27,21,9,-3),\\
 (1,-3,-27,21,9),\\
 (1,9,-3,-27,21),\\
 (1,21,9,-3,-27)
 \end{array}\right\}.
 \label{eq:A29}
\end{equation}
For reference, the mod-$29$ moment equations produce $932$ labeled candidates; imposing the $28$ nonzero correlations reduces this set to the four vectors in \eqref{eq:A29}.

\emph{2) Direct common refinement at $203$.}  Since every orbit length in $(1,3,3)$ is coprime to every orbit length in $(1,7,7,7,7)$, the multiplier orbits in $\Z_{203}$ are the cells of a $3\times5$ array $X=(x_{ij})$.  For $(B,A)\in\mathcal B_7\times\mathcal A_{29}$, every refinement satisfies
\begin{align}
 A_j&=x_{0j}+3x_{1j}+3x_{2j},\label{eq:203col}\\
 B_i&=x_{i0}+7\sum_{j=1}^{4}x_{ij},\label{eq:203row}\\
 \sum_{i=0}^{2}\sum_{j=0}^{4}r_iq_jx_{ij}^2&=9091,
 \label{eq:203sq}
\end{align}
where $r=(1,3,3)$, $q=(1,7,7,7,7)$, and
\begin{equation}
 x_{ij}\in\{-45,-43,\ldots,43,45\}.
\end{equation}
Each array determines a multiplier-invariant bipolar compression $c_{203}$ and must satisfy
\begin{equation}
 R_X(s):=\sum_{t\in\Z_{203}}c_{203}(t)c_{203}(t+s)=-45,
 \qquad s\neq0.
 \label{eq:203corr}
\end{equation}
For a fixed column margin $A_j$, the numbers of odd triples satisfying \eqref{eq:203col} are
\begin{center}
\begin{tabular}{c|rrrrr}
$A_j$ & $1$ & $-27$ & $21$ & $9$ & $-3$\\\hline
count & 634 & 652 & 660 & 670 & 672
\end{tabular}
\end{center}
Exact meet-in-the-middle matching of the remaining margins and square sum gives the initial counts in Table~\ref{tab:203}. Successively imposing correlation shifts $1$, $2$, and $3$ reduces all $363352$ arrays to the empty set. Hence no common refinement exists.
\end{IEEEproof}

\begin{table}[t]
\caption{Cumulative common-refinement verification at $w=203$}
\label{tab:203}
\centering
\begin{tabular}{crrrr}
\toprule
$B_0$ & Initial & $+1$ & $+2$ & $+3$\\
\midrule
$-59$ & 125936 & 562 & 2 & 0\\
$7$   & 120696 & 440 & 2 & 0\\
$49$  & 116720 & 452 & 0 & 0\\
\midrule
Total & 363352 & 1454 & 4 & 0\\
\bottomrule
\end{tabular}
\end{table}

\begin{remark}
After shifts $1$ and $2$, only four arrays remain. Their shift-$3$ correlations are $-29,75,-29,75$, respectively, rather than the required value $-45$. Retaining these four penultimate arrays in the verification output provides a short terminal check in addition to the aggregate zero count.
\end{remark}

\section{Exact Computational Verification}
The computer-assisted parts of the three nonexistence proofs are completed by exact exhaustive verification over the explicitly defined finite residual sets above. No floating-point approximation, randomized search, heuristic cutoff, or external solver is used.

For each case, the verification program enumerates all bounded integer configurations satisfying the displayed parity, orbit, moment, and projection constraints. Every subsequent filter is an exact necessary equality stated in the corresponding proof. Consequently, an empty terminal set completes the corresponding finite elimination. The programs do not search for empirical patterns; they exhaust the explicitly defined finite candidate sets in Sections~IV--VI.

Table~\ref{tab:audit} records the intermediate cardinalities. Meet-in-the-middle is used only to reorganize a finite Cartesian product; every matched pair is checked against the original equations, so the enumerated set is unchanged.

\begin{table}[t]
\caption{Audit of the exact computational verification}
\label{tab:audit}
\centering
\footnotesize
\begin{tabular}{p{0.10\columnwidth}p{0.23\columnwidth}p{0.52\columnwidth}}
\toprule
$N$ & Stage & Exact count\\
\midrule
9215 & $485$ with $5,97$ & $10$ unordered multisets $\to4$ feasible types $\to2880$ labeled tuples\\
8835 & $19\to57$ & $3$ mod-$19$ solutions $\to2$ compatible lifts\\
8835 & $31\to155$ & $811821$ moment tuples $\to9$ mod-$31$ solutions; $1904$ lift pre-candidates $\to2$ full lifts\\
9135 & $7,29$ & $6$ full mod-$7$ solutions; $932$ mod-$29$ moment tuples $\to4$ full solutions\\
\bottomrule
\end{tabular}
\end{table}

The terminal cumulative cardinalities are
\begin{equation}
\begin{array}{ccl}
9215:&2880\to48\to0,& s=1,5,\\
8835:&12840\to236\to12\to0,& s=19,57,1,\\
9135:&363352\to1454\to4\to0,& s=1,2,3.
\end{array}
\label{eq:terminal-counts}
\end{equation}
The supplementary archive contains one MATLAB verification program for each of the three main cases, together with a master script that executes them consecutively. Each program reconstructs the relevant multiplier orbits and finite candidate sets directly from the stated constraints and verifies the intermediate and terminal cardinalities by explicit checks. Additional short programs verify Proposition~\ref{prop:strict-separation}, Propositions~\ref{prop:n27}--\ref{prop:n627}, and the modular-gap examples. All computations are implemented in MATLAB using deterministic exact integer operations. The README specifies the filenames and execution commands, and a SHA-256 manifest records the file hashes.

\section{Conclusion}
This paper develops a common-refinement theory for quotient compressions of binary ideal sequences and cyclic Hadamard difference sets. The central idea is to treat quotient compressions at different levels not as independent necessary conditions, but as compatible projections of the same underlying difference set. By organizing affine multiplier orbits through the refinement matrices $M_{u,v}$, this global compatibility becomes a bounded integer-image condition and, at the full-group level, a binary-image condition. The resulting hierarchy yields exact-support, modular-gap, lattice, and simultaneous-refinement obstructions that reveal structural information inaccessible to quotientwise analysis alone.

The theory exhibits substantial resolving power at several levels. For $N=27$ and $627$, it recasts known nonexistence arguments as short refinement obstructions. Under a deliberately restricted uniform protocol below $10000$, modular-gap and exact terminal-support tests eliminate $300$ additional periods among the $838$ candidates surviving the corresponding local baseline, even without nonzero contracted correlation equations or case-specific common refinements. The strict-separation result at $N=9215$ further shows that a quotient compression can satisfy the complete contracted correlation equations, multiplier invariance, and the relevant lower-quotient projections, yet still fail to admit a full-group binary refinement.

The three principal cases $N=9215$, $8835$, and $9135$ were selected from the seven long-standing open cases below $10000$ to illustrate different forms of the common-refinement theory. Their nonexistence is established through full-group refinement, multilevel common refinement, and direct common refinement, respectively, with the remaining finite searches completed by exact computational verification. These representative applications demonstrate that the same underlying theory adapts effectively to distinct quotient structures.

The principal contribution of the paper is therefore the common-refinement theory and the methodology built upon it, with the three resolved open cases serving as demonstrations of its strength rather than isolated parameter-specific results. Our preliminary tests indicate that the same framework can also be applied to the remaining four cases $3439$, $4355$, $8591$, and $9423$. More broadly, the common-refinement viewpoint provides a systematic way to exploit global compatibility among quotient descriptions and opens a new route for difficult existence and nonexistence problems in which several local projections must arise from a common underlying combinatorial object.

\end{document}